\documentclass[11pt,a4paper]{article}
\usepackage[T1]{fontenc}
\usepackage{lmodern}
\usepackage[hmargin=24mm,vmargin=23mm]{geometry}
\usepackage{amsmath,amssymb,amsthm,microtype}
\usepackage[hidelinks]{hyperref}
\hypersetup{pdftitle={Exact Counting and Quantum Simulation on Grids and Graphs of Polynomial Growth},
 pdfauthor={Kirill Osipov}}
\newtheorem{theorem}{Theorem}[section]
\newtheorem{lemma}[theorem]{Lemma}
\newtheorem{corollary}[theorem]{Corollary}
\theoremstyle{definition}
\newtheorem{example}[theorem]{Example}
\newcommand{\Z}{\mathbb Z}
\newcommand{\Q}{\mathbb Q}
\newcommand{\F}{\mathbb F}
\newcommand{\R}{\mathbb R}
\newcommand{\C}{\mathbb C}
\newcommand{\OK}{\mathcal O_F}
\newcommand{\Tr}{\operatorname{Tr}}
\newcommand{\sgn}{\operatorname{sgn}}
\newcommand{\sig}{\operatorname{sig}}
\newcommand{\wt}{\operatorname{wt}}
\newcommand{\ind}{\mathbf 1}
\newcommand{\cost}{S_d(T)}
\newcommand{\tape}{\operatorname{tape}}
\newcommand{\ctrl}{\operatorname{ctrl}}
\newcommand{\poly}{\operatorname{poly}}
\newcommand{\acc}{\mathrm{acc}}
\newcommand{\grid}{\mathcal G}

\newcommand{\arxiv}[1]{\href{https://arxiv.org/abs/#1}{arXiv:#1}}
\newcommand{\doi}[1]{\href{https://doi.org/#1}{doi:#1}}
\allowdisplaybreaks[1]
\newcommand{\topic}[1]{\par\addvspace{1.5ex}\noindent\textbf{#1}\enspace\ignorespaces}
\title{Exact Counting and Quantum Simulation\\on Grids and Graphs of Polynomial Growth}
\author{Kirill Osipov}
\date{December 2026}
\begin{document}
\maketitle
\setlength{\abovedisplayskip}{8pt plus 2pt minus 3pt}
\setlength{\belowdisplayskip}{8pt plus 2pt minus 3pt}

\begin{abstract}
For fixed $d\ge1$ we compute any bit of the number of accepting
$T$-step paths of a machine with one work head on $\mathbb Z^d$
and a fixed number of read-only input heads in deterministic space
$O((T\log T)^{d/(d+1)})$, given binary $T\ge\max(2,|x|)$.
This matches Loui's decision bound on the common model.
Each history chooses a unique sparse cut by binary subdivision,
certified by logarithmically many additive totals per cut.
The bound extends to algebraic integer weights and exact scaled
probabilities for terminally measured quantum machines with
algebraic amplitudes. A witness of $q\ge2$ qubits adds $O(q\log q)$ space.

The same bounds hold for effective graph tapes of ball growth
$O(r^d)$ with a doubling metric. Growth alone costs one extra
logarithm inside the power. On grids we remove the logarithm
under separate restrictions on motion, persistent accesses or
prediction errors. Unrestricted removal would give ordinary
multitape count bits in $O(t/(\log t)^{d/(d+1)})$ space.
\end{abstract}

\section{Introduction}

A stationary path is sparse for every grid shift. A path oscillating
on one edge can be sparse for all but one. Summing over sparse
shifts therefore gives histories different multiplicities and can
destroy quantum cancellation. We select one shift per history by
additive tests.

Fix $d\ge1$, $T\ge\max(2,|x|)$, $\alpha=d/(d+1)$ and
$\cost=(T\log T)^\alpha$. Write $\log u=\log_2\max\{2,u\}$.
Space counts deterministic work bits. The simulator reads $x$,
binary $T$ and query indices. The fixed source sees only $x$.
One head works on $\Z^d$ and a fixed number move independently
on the endmarked read-only input. Motion may depend on symbols
and branch choices. Unless specified, the work tape starts blank,
initial descriptors are fixed and acceptance tests terminal control.

\begin{theorem}[Exact path counting]\label{thm:count}
Given $x$, a binary horizon $T$ and a bit index, one can compute the
requested bit of the number of accepting $T$-step paths of a machine
with one work head on $\Z^d$ in deterministic space $O(\cost)$.
The same bound holds for the sum of products of fixed integer
transition weights, including negative weights.
\end{theorem}

\begin{theorem}[Quantum simulation]\label{thm:quantum}
Suppose the step operator is unitary with fixed algebraic amplitudes and only
the terminal control is measured. For some fixed positive integer
$\Delta$ and number field $F\subset\C$, any bit of any coordinate of
$\Delta^{2T}\Pr(E)$ in a fixed integral basis is computable in
$O(\cost)$ space for any fixed terminal event $E$ and the specified basis start.
This suffices for bounded error and postselected bounded error.

For a verifier with $0\le q\le T$ witness qubits in cells $(i,0,\ldots,0)$,
$0\le i<q$, the promise that the maximum acceptance probability over normalized witnesses is
at least $2/3$ or at most $1/3$ is decidable in
$O(\cost+q\log q)$ space, given $q$ in binary and all nonwitness cells blank.
\end{theorem}

In $m$ steps a sparse grid of side $W$ costs $O((1+m/W)\log T)$
bits for crossings and $O(W^d+\log T)$ for one cube's midpoint.
Balancing these costs after each time bisection makes them
decrease geometrically. We certify a shift with $O(\log W)$
exact totals, avoiding a counter for every shift.

Appendix~\ref{sec:graph} treats graphs. Sections~\ref{sec:motion}--\ref{sec:packets}
give restricted log-free bounds. Section~\ref{sec:transfer}
derives the multitape consequence of unrestricted removal.

\subsection{Relation to previous work}\label{sec:related}

Loui~\cite{Loui,LouiThesis} separates space and time for decision.
In~\cite[Chapter~2]{LouiThesis} the constructible bound $T(n)\ge n$
need only cover a shortest accepting path on yes-instances. We
preserve every labelled path at an explicit horizon by certifying
one cut and carrying its exact subtotals. For single-tape simulation
at $T\ge n^2$ see Paterson~\cite{Paterson} and Li\'skiewicz and
Lory\'s~\cite{LL}. Ku\v{z}elka~\cite{Kuzelka} studies counting at
the $n\log n$ threshold. OpenAI's $O(T^{2/5}\poly(\log T))$
bound~\cite{OAI} concerns a single deterministic run.

Anthropic~\cite[Theorem~1]{Anthropic} uses algebraic crossing
expansions for fixed-width CNF counting. For ordinary multitape
machines Cruz~\cite[Lemma~2.2, Theorems~2.3 and~7.1]{Cruz}
and Ben Daniel~\cite[Theorems~1--2, Corollary~3]{BenDaniel}
give $O(T/\sqrt{\log T})$ space for counting, with the latter
also treating quantum weights. We use Ben Daniel's paired paths,
modular arithmetic and witness trace powering. His results also
cover intermediate measurements and, for bounded error, polynomial-time
computable amplitudes.

\section{A weighted formulation}\label{sec:model}

At step $i$ the control and scanned symbols at time $i-1$
determine the available labels and weights. Each label writes
at departure, updates control, moves each input head by at most
one and displaces the work head by $\delta\in\{-1,0,1\}^d$.
Arrival is first read at the next step. Distinct labels count
separately even with identical effects. The work head starts at zero.
A configuration records the control, all head positions and a
work tape of finite support.

Fix a number field $F$, its ring of algebraic integers $\OK$ and
an integral basis $\beta_1,\ldots,\beta_h$. Elements of $\OK$ have
integer coordinates, multiplied using the fixed expansions of
$\beta_i\beta_j$. A path's weight $\wt(\pi)$ is the product of its
label weights in $\OK$. Query a coordinate's sign bit (one for
negative) or a magnitude bit numbered from zero at the low end.
Saturate binary indices past the length bound of
Section~\ref{sec:arithmetic}, returning zero for excess bits.

Take a fixed number $b\ge1$ of paths $\boldsymbol\pi=(\pi_1,\ldots,\pi_b)$ with separate heads and tapes, possibly
different fixed transition systems and a common work alphabet.
Write $\ctrl(c)$ for control and all head positions, $\tape(c)$
for the full work tape. Their sole coupling is the terminal test
\begin{equation}\label{eq:terminal}
 B\bigl(\ctrl(c_1),\ldots,\ctrl(c_b)\bigr)=1,\qquad
 \tape(c_1)=\cdots=\tape(c_b),
\end{equation}
where $c_j$ is the final configuration of path $j$ and $B$ is a fixed $O(\log T)$-space predicate on final descriptors.
For $b=1$ the tape test is vacuous. Allow separate initial basis
configurations with control, input positions and work symbols by
coordinate available in $O(\log T)$ space from $x,T$ and read-only
auxiliary strings of at most $T$ bits per path. Initial tapes are
blank outside $[-T,T]^d$. Caller-stored strings are charged separately.

\begin{theorem}[Weighted path tuples]\label{thm:tuple}
With the preceding conventions, define
\[
 Z=\sum_{\boldsymbol\pi\ \text{passing }\eqref{eq:terminal}}
          \prod_{j=1}^b\wt(\pi_j),
\]
where each path has length $T$. Any bit of any coordinate of $Z$ is
computable in deterministic space $O(\cost)$. The same space suffices for all coordinates
modulo any $O(\log T)$-bit integer $M\ge2$.
\end{theorem}

\section{A sparse grid with a short certificate}\label{sec:shift}

Fix a history of $b$ paths in an integer box $R$ over the $m=r-l$
steps $(l,r]$. Paths may be absent from $R$. Only \emph{internal}
moves, with both ends in $R$, count when cutting $R$.

For any $W\ge2$ and $0\le u<W$, let $\grid_u$ be the partition into
cubes
\[
 Q_u(k)=\Z^d\cap
 \prod_{\ell=1}^d (u+k_\ell W,\ u+(k_\ell+1)W],
 \qquad k\in\Z^d .
\]
Intersect with $R$ and discard empty pieces. For a move from $z$ to
$z+\delta$ put
\[
 L_W(z,\delta)=\{\min(z_\ell,z_\ell+\delta_\ell)\bmod W:
                              \delta_\ell\ne0\}.
\]
We use nonnegative residues. The endpoints of an internal move
lie in different pieces of $\grid_u$ exactly when $u\in L_W(z,\delta)$.
Repeated residues in a simultaneous move are counted only once.
Fix $\rho$ before any choices are made. Use $\rho=d$, or
$\rho=1$ if all machines allow only axis moves and stays.
If $C_u$ counts internal crossings at $u$ over all paths, then
\begin{equation}\label{eq:mass}
 \sum_{u=0}^{W-1} C_u\le H,\qquad H=b\rho m .
\end{equation}
For an interval $J$ of shifts write $C(J)=\sum_{u\in J}C_u$.

\begin{lemma}[Binary selection]\label{lem:select}
There is a deterministic rule assigning each history a shift $u$
with $C_u\le\lfloor H/W\rfloor$. For a specified $u$, membership
in its class is determined by at most $\lceil\log W\rceil$ tests
on additive totals, each between zero and $H$.
\end{lemma}
\begin{proof}
Start with $J=[0,W)$ and maintain $WC(J)\le H|J|$, initially
true by \eqref{eq:mass}. For $|J|>1$ let $A$ be its first
$\lfloor |J|/2\rfloor$ elements. Descend to $A$ if
\begin{equation}\label{eq:choose}
                W C(A)\le H|A|,
\end{equation}
and otherwise to $J\setminus A$, which satisfies the invariant
strictly by subtraction. This reaches a sparse singleton within
$\lceil\log W\rceil$ tests. Given $u$, the tested intervals and
required turns are fixed. Each $C(A)$ adds
$|L_W(z,\delta)\cap A|$ over internal moves.
\end{proof}

\begin{example}
For six steps on the line with $W=3$, a stationary path is sparse
at all shifts and a path alternating between zero and one has
counts $(6,0,0)$. Summing over sparse shifts counts them five
times in total. The rule selects zero and one respectively.
\end{example}

\section{Local problems and their boundary data}\label{sec:local}

Write $\mathcal V$ for the sum of local history weights over
$(l,r]$ in $R$, computed in $\OK/M\OK$ by reducing coordinates
and multiplication tables modulo $M$.

\topic{Schedule and endpoints.}
For each path retain the tape in $R$ and either its descriptor
with work head in $R$ or an absent marker. The schedule gives
initial presence and every change, in strict time order per path.
An event $(i,z,\delta,s',\mathbf h')$ specifies step, departure,
displacement, new control and input positions, with exactly one
of $z,z+\delta$ in $R$. Check directions and endpoints.
From inside perform a legal labelled step, writing and paying at
departure. On exit verify the entire event. Entry installs the
arrival descriptor without a tape operation. Entry and continued
absence are forced with weight one. Forbid unlisted events.

Nonroot calls have fixed endpoints. At the root $R=[-T,T]^d$
all paths are present throughout. Read initial tapes by cell,
enumerate final descriptors passing $B$ and impose final tape
equality piecewise.

\topic{Exact targets.}
A call includes only histories realizing its prescribed endpoints,
schedule and vector $\mathbf v$ of exact nonnegative totals.
The root vector is empty. For each coordinate $(R_0,W_0,A_0)$ from an
ancestor, a transition performed in $R$ contributes
\begin{equation}\label{eq:stat}
 \ind_{\{z,z+\delta\in R_0\}}\,
            |L_{W_0}(z,\delta)\cap A_0|
\end{equation}
at its departure. Entries and absences contribute zero. Keep the
reference box $R_0$ unchanged. An exit at the present scale can
still be internal to $R_0$. Targets are never reduced modulo $M$.

\topic{Cutting a box.}
For $m=r-l\ge2$ choose $W$ as in Section~\ref{sec:space}.
Enumerate the proposed shift $u$ and the vector $\mathbf h$ of
exact totals in $[0,H]$ along its selection branch. Check every
turn of \eqref{eq:choose} and append the corresponding descriptions
$(R,W,A)$ with target $(\mathbf v,\mathbf h)$.

Enumerate a record $\Sigma$ of internal steps between pieces, in
event format, totalling at most $\lfloor H/W\rfloor$ entries over
all paths. Use one strictly ordered list per path, lengths first
and canonical fields without free padding. Check step, state,
displacement and position ranges and require both cells in $R$
in distinct pieces. Merge each list with the inherited schedule,
rejecting time collisions. Starting from the initial descriptor
or absence, follow the current piece. An entry installs its arrival
piece, an exit leaves the current piece, and a crossing does both.
Between events occupancy is unchanged. Check every departure
piece and endpoint membership. Project to a piece by keeping
exactly those events with one endpoint in it.

\begin{lemma}[Gluing with targets]\label{lem:glue}
For fixed shift and record, before testing totals, restriction is
a weight-preserving bijection between parent histories inducing
that record and tuples of piece histories with the projected
schedules and endpoint restrictions. All totals add across pieces.
\end{lemma}
\begin{proof}
A performed transition has a unique owner, its departure piece.
It keeps the label, write, weight and all contributions to
\eqref{eq:stat}. An arrival from another piece is forced.
Conversely, assemble the piece tapes at each time. By induction
the unique present piece, if any, sees the actual descriptor and
scanned symbol. At a crossing its checked outgoing descriptor
is precisely the one installed by the receiving piece. Parent
entries and exits obey the same schedule. This recovers every
label, including distinct labels with identical effects.

At the root, summing over one common final tape restriction per
piece enforces \eqref{eq:terminal} exactly, including cells never
visited. Elsewhere each path keeps its own tape even during
absence. A wholly absent path has just the identity update.
\end{proof}

\section{Alternating spatial cuts and time bisection}\label{sec:space}

Fix the record and augmented targets. Order all pieces, even
untouched ones, by cube index. The index ranges are Cartesian,
so any rank among at most $(2T+1)^d$ pieces decodes in logarithmic
space. For consecutive pieces $J$ let $P(J,\mathbf a)$ sum the
products of local weights with combined target $\mathbf a$.
Split a nonsingleton $J$ into nearly equal halves and evaluate
\begin{equation}\label{eq:convolution}
 P(J,\mathbf a)=\sum_{0\le \mathbf c\le \mathbf a}
       P(J_1,\mathbf c)P(J_2,\mathbf a-\mathbf c).
\end{equation}
Here inequalities are coordinatewise.

For a singleton $Q$ take endpoints $s,t$ as in Lemma~\ref{lem:glue},
summing over the permitted final restrictions at the root.
For fixed $s,t$ put $k=\lfloor(l+r)/2\rfloor$ and evaluate
\begin{equation}\label{eq:bisect}
 \sum_{z}\sum_{0\le\mathbf c\le\mathbf a}
 \mathcal V(Q,l,k;s,z;\mathbf c)\,
 \mathcal V(Q,k,r;z,t;\mathbf a-\mathbf c),
\end{equation}
using the induced schedules and inherited descriptions. In this
weighted version of Savitch's recursion~\cite{Savitch}, $z$ ranges
once over every configuration with the prescribed occupancy at
time $k$, including the tape of every absent path. An event at $k$
belongs to the first half. Its effect is already in $z$. Each half of
length at least two chooses its own grid. At length one enumerate
the constantly many label tuples at present heads, checking the
schedule, endpoints and exact totals directly.

Finally sum the product over the records, shifts and branch
totals and, at the root, the permitted final descriptors.

\begin{theorem}[Modular evaluation]\label{thm:mod}
The preceding recursion evaluates the weighted sum modulo $M$
without multiplicity, for every modulus of $O(\log T)$ bits.
\end{theorem}
\begin{proof}
Induct on $m$, the base case being direct. Each history has
one selected shift, one vector of actual test totals and one
crossing record within budget. Conversely the enforced totals
certify every turn on the proposed branch. By Lemma~\ref{lem:glue}
the tuple of piece histories is unique. It fixes the left subtotal
in \eqref{eq:convolution}, the midpoint and first-half subtotal in
\eqref{eq:bisect}. Conversely those midpoint data concatenate the
halves uniquely. By induction every transition pays once at a
base step, even when it exits several nested boxes.
\end{proof}

\subsection{Space accounting}

Set $\Lambda=\lceil\log T\rceil$ and
$W=W(m)=\lceil(m\Lambda)^{1/(d+1)}\rceil$ for $m\ge2$, using
integer comparisons in $O(\Lambda)$ bits. A single-piece cut
also makes progress because time decreases.

\topic{Live data.}
Store only the current $\Sigma$ in $O((1+m/W)\Lambda)$ bits.
For an inherited event scan the active ancestor records at the
requested step and retain events with exactly one endpoint in
the box. Such a step first appeared at the cut separating its
endpoints, so it cannot be internal again. Collision checks
exclude duplicates. Recover occupancy from the left endpoint
(which includes any entry at the preceding split) and the events
since then. No schedule is copied.

Product frames share the record. Only a singleton allocates tapes,
using $O(W^d+\Lambda)$ bits for endpoints and midpoint. Save the
first child's residue and reuse its space for the second, retaining
the midpoint and loop indices. Offsets into polynomial-size frames
use $O(\Lambda)$ bits.

There are $O(\Lambda)$ generations of $O(\Lambda)$ statistics
each. A target with its descriptions thus needs $O(\Lambda^3)$
bits. The balanced product has depth $O(\Lambda)$ per time scale
and retains only targets, ranks and a constant number of residues
per frame. For additional live space $D(m)$, excluding the caller's
data, this gives
\[
 D(m)\le \max_{h\in\{\lfloor m/2\rfloor,\lceil m/2\rceil\}}D(h)
   +O\bigl(W^d+(1+m/W)\Lambda+\Lambda^4\bigr).
\]
At $m=1$ the endpoints are read in place and $O(\Lambda^3)$
bits suffice. The bounds also cover rejected guesses, since
records are capped before allocation. Now
$W^d+(m/W)\Lambda=O((m\Lambda)^\alpha)$ and time at depth $j$
is at most $\lceil T/2^j\rceil$. The geometric sum gives
\begin{equation}\label{eq:cost}
 O\left(\sum_{j=0}^{\lceil\log T\rceil}
          (\lceil T/2^j\rceil\Lambda)^\alpha+\Lambda^5\right)
       =O((T\log T)^\alpha).
\end{equation}
This proves the modular part of Theorem~\ref{thm:tuple}.

\section{Exact coordinates and comparisons}\label{sec:arithmetic}

Let $\|z\|$ be the sum of absolute integral-basis coordinates.
Choose an integer $C\ge1$ bounding all $\|\beta_i\beta_j\|$, so
$\|zw\|\le C\|z\|\|w\|$. If integers $A,R\ge1$ bound label norms and
branching respectively, at most $R^{bT}$ products contribute and
\begin{equation}\label{eq:coord}
 \|Z\|\le (CAR)^{bT}<2^{B_0},\qquad
 B_0=1+bT\lceil\log_2(2CAR)\rceil .
\end{equation}

\begin{lemma}[Bit reconstruction]\label{lem:crt}
Suppose an integer $z$ satisfies $|z|<2^B$, where $B\ge1$ is given
in binary and bounded by a fixed polynomial in $T$. Suppose residues of $z$
are available for each prime $p$ of $O(\log T)$ bits. Sign and
magnitude bits of $z$ can be computed using one residue computation
at a time and $O(\log^2 T)$ additional space.
\end{lemma}

\begin{proof}
Enumerate the first $B+2$ primes $p_i$ by trial division.
They have $O(\log T)$ bits. Indeed for $n\ge3$,
$2^n\le\binom{2n}{n}\le(2n)^{\pi(2n)}$, where $\pi$ counts primes.
The largest binomial term gives the lower bound. Each $p^j\le2n$
adds $\lfloor 2n/p^j\rfloor-2\lfloor n/p^j\rfloor\le1$ to the
exponent of $p$, so each prime contributes at most $2n$.
Take $n$ a sufficiently large constant times $B^2$.

Let $P=\prod_i p_i$ and $P_i=\prod_{j\ne i}p_j$. Find
$0\le c_i<p_i$ with $c_iP_i\equiv z\bmod p_i$ by small modular
products and search. Then $Y=\sum_i c_iP_i<(B+2)P$ agrees with
$z$ modulo every $p_i$. Subtract the largest $jP\le Y$ by trying
$j=0,\ldots,B+1$. The remainder $R$ represents $z$ as $R$ if
$2R<P$, else $R-P$, since $P>2^{B+1}$.

Use balanced trees for sums and products of these polynomial-bit
integers. Regenerate bits on demand. To get product bit $k$ scan
columns $i=0,\ldots,k$, adding to the carry all bit products
whose positions sum to $i$. Output parity and halve rounding down.
Carries are bounded by the bit length. Use ordinary carry or
borrow scans for addition or subtraction and compare high bits
first. The trees have combined depth $O(\log T)$ and use
$O(\log T)$ bits per frame, with one residue query active.
\end{proof}

Together with \eqref{eq:coord} this proves Theorem~\ref{thm:tuple},
hence Theorem~\ref{thm:count} for $b=1,F=\Q$.

\begin{lemma}\label{lem:sign}
For a fixed number field $F\subset\C$ with a specified embedding
and a real $z\in F$ with rational coordinates in a fixed basis over
$\Q$, each of bit length at most $\poly(T)$, the sign of $z$ can be
determined in $O(\log^2 T)$ space in addition to bit access to the
coordinates.
\end{lemma}
\begin{proof}
Write $z=g(\theta)$ by fixed rational basis change, where $\theta$
generates $F\cap\R$ over $\Q$, $f$ is its minimal polynomial and
$\deg g<\deg f$. Fix rational endpoints $l<r$ isolating $\theta$
among the real roots of $f$, neither a root. Put $h=(X-l)(r-X)$.
For $w\in\Q[X]$ let $H_w$ represent the trace form
$(a,b)\mapsto\Tr_{\Q[X]/(f)\,/\,\Q}(wab)$ in the power basis.
The Hermite signature formula~\cite[Theorem~1.3]{Hermite} gives
\[
 \sig H_w=\sum_{\xi\in\R:\, f(\xi)=0}\sgn w(\xi),
 \qquad 2\sgn z=\sig H_g+\sig H_{hg}.
\]
Indeed evaluation at the real roots and one root of each conjugate
pair identifies the real algebra with a product of copies of $\R$
and $\C$. This follows by interpolation since $f$ has simple roots.
Each real factor contributes its sign. On a complex factor the
form is $2\operatorname{Re}(wab)$, whose matrix in $1,i$ has
trace zero, hence signature zero.
Only at $\theta$ is $h$ positive among the real roots.

Compute signatures by symmetric elimination. If every diagonal
vanishes, a nonzero off-diagonal gives a pivot by adding the two
basis vectors. Stop at a zero matrix. Congruence preserves inertia,
so sum the pivot signs. Dimension is fixed and only constantly many
rational operations on polynomial-bit integers are needed. Regenerate
bits as in Lemma~\ref{lem:crt}. This includes $z=0$.
\end{proof}

\section{Applications}\label{sec:applications}

\topic{Classical clocks.}
Pad halts uniquely with unit weight for path counts. For one fair
coin per step keep both choices on ignored coins, even after halting.
Strict majority compares twice the accepting count with $2^T$.
For classical deciders with explicit halts and horizon-independent
rules and initialization, double from $\max(2,|x|)$ until the
unweighted count still running vanishes. Reuse space. The cap is
within twice the larger of the starting horizon and worst-case time.

\topic{Paired paths.}
Let $U$ act unitarily on the basis of complete configurations,
adding amplitudes of coincident labels. Take $F$ generated by the
amplitudes and their conjugates. Multiply by a fixed positive
integer $\Delta$ clearing their integral-basis denominators.
For the witness embedding $J_x|y\rangle=|x,y\rangle$ and
terminal projector $\Pi_E$ put
\[
 A_{cy}=\Delta^T\langle c|U^T|x,y\rangle,\qquad
 H_E=J_x^*(U^T)^*\Pi_E U^T J_x,\qquad G_E=\Delta^{2T}H_E .
\]
For any unit witness $\psi$, the event probability is
$\|\Pi_EU^TJ_x\psi\|_2^2=\psi^*H_E\psi$, so $0\preceq H_E\preceq I$.
Expanding the finite path sums gives
\begin{equation}\label{eq:pair}
 (G_E)_{yz}=\sum_{c:\,E}\overline{A_{cy}}A_{cz}
 =\sum_{\substack{\pi_1:y\to c,\ \pi_2:z\to c\\c:\,E}}
         \overline{\wt(\pi_1)}\,\wt(\pi_2).
\end{equation}
Apply Theorem~\ref{thm:tuple} to two paths. Conjugate the row
weights before reduction, a fixed $\Z$-linear operation preserving
$\OK$. Require a common final control in $E$ and equal head positions.
The tape test in \eqref{eq:terminal} completes endpoint equality,
so interference occurs exactly within each basis endpoint.

Without a witness $H_E=\Pr(E)$. For acceptance $A$ use the sign
of $2G_A-\Delta^{2T}$. With postselection on $P$ of positive
probability the acceptance probability is $\Pr(A\cap P)/\Pr(P)$.
Use $2G_{A\cap P}-G_P$ with the $2/3$ versus $1/3$ promise on
this conditional probability. By \eqref{eq:coord}, Lemmas~\ref{lem:crt}
and~\ref{lem:sign} suffice even for arbitrarily small positive mass.

\topic{A quantum witness.}
Embed the $q$ bits in the specified cells using two basis symbols,
with all other cells blank, and extend linearly. Write $H=H_{\acc}$
and $G=G_{\acc}$. The maximum acceptance is $\lambda_{\max}(H)$
by diagonalization. Take $m=q+2$ as in
Ben Daniel~\cite[proof of Corollary~3]{BenDaniel}. Positivity gives
\begin{align*}
 \lambda_{\max}(H)\ge 2/3
 &\ \Longrightarrow\ \Tr(H^m)\ge (2/3)^m,\\
 \lambda_{\max}(H)\le 1/3
 &\ \Longrightarrow\ \Tr(H^m)\le 2^q(1/3)^m
                              =\tfrac14(2/3)^m .
\end{align*}
The accepting test is therefore positivity of the real algebraic integer
\begin{equation}\label{eq:decision}
       2\cdot 3^m\Tr(G^m)-2^m\Delta^{2Tm}.
\end{equation}

For each prime from Lemma~\ref{lem:crt}, sum the diagonal
entries of $G^m$ modulo $p$. For $r\ge2$ use
\[
 (G^r)_{yz}=\sum_{v\in\{0,1\}^q}
 (G^{\lfloor r/2\rfloor})_{yv}
 (G^{\lceil r/2\rceil})_{vz}.
\]
At $r=1$ use \eqref{eq:pair} and Theorem~\ref{thm:tuple}
with the two caller-stored basis strings as read-only data.
Each of $O(\log q)$ levels retains constantly many $q$-bit
indices, an exponent and residues. Thus the space is
$O(\cost+(q+\log T)\log q)=O(\cost+q\log q)$.

To check reconstruction explicitly, each entry of $G$ has norm
less than $2^{B_0}$ by \eqref{eq:coord} with $b=2$. The trace
expands into $2^{qm}$ products of $m$ entries. Hence its norm is
bounded by $2^{qm} C^{m-1}2^{mB_0}$. With
$C_* = \max(2,C,\Delta,\|1\|)$, a sufficient bit bound for each
coordinate of \eqref{eq:decision} is
\[
 B=4+qm+mB_0+3m+(m+2Tm+1)\lceil\log_2 C_*\rceil .
\]
This is $O((q+2)T)$, including $q=0$. Compute
\eqref{eq:decision} modulo each prime before reconstruction. Apply
Lemmas~\ref{lem:crt} and~\ref{lem:sign} to finish the proof of
Theorem~\ref{thm:quantum}.

For language versions, $T$ and $q$ must be generated within the
bound. Classical padding need not preserve unitarity. The paired
paths couple only at the end. Two writable heads on one tape could
read in distinct cubes at every step without crossing a boundary.

\section{Removing timestamps and bounding motion}\label{sec:motion}
Write $S=\lceil T^\alpha\rceil$ and retain
$\Lambda=\lceil\log T\rceil$. For the paths of
Theorem~\ref{thm:tuple} put
\[
 v=\sum_{p=1}^b\sum_{i=1}^T
 \left(\sum_{j=2}^d |\delta_{p,i,j}|+
       \sum_a |h_{p,i,a}-h_{p,i-1,a}|\right).
\]
Here $h_{p,i,a}$ is input head $a$'s position on path $p$ at
time $i$. Reversals count toward $v$. The first work coordinate
can be any one fixed axis.

\begin{theorem}[Motion bound]\label{thm:motion}
Given a nonnegative integer $V$ in binary, the sum restricted to
$v\le V$ in Theorem~\ref{thm:tuple} admits the same modular and bit
queries in space
\[
 O\left(\left[T\log\frac{V}{S}\right]^\alpha\right).
\]
In particular, $V=O(S)$ gives $O(T^\alpha)$ space. On the line
with all input initially on the work tape and no independent input
head this gives $O(\sqrt T)$. On the line with two-way input heads
the unrestricted sum also admits space $O(\sqrt{T\log |x|})$.
\end{theorem}

\subsection{Local words}

Set $\lambda=\lceil\log(V/S)\rceil$ after capping $V$ at
the trivial machine-dependent $O(T)$ maximum. In each path's
local word keep all internal steps (including stays), exits and
entries, deleting only steps absent at both ends. Retain the
initial presence and ordered boundary events without times.
Prescribe word lengths $\ell_p$ including entries, all $T$ at
the root, and put $m=\max_p\ell_p$. Track $v$ as a further exact
target charged at departures, summing over root values through $V$.
For $m\le1$ test each path directly, requiring equal endpoints
and no events for an empty word.

For $m\ge2$ choose $W=\lceil(m\lambda)^{1/(d+1)}\rceil$.
Use a shift $u_j$ separately in each coordinate of the grid.
Let $a_j$ count all internal moves changing coordinate $j$ in this
call. For such a move put one mark at
$\min(z_j,z_j+\delta_j)\bmod W$. Apply Lemma~\ref{lem:select}
to this histogram with budget $a_j$. Enumerate the $a_j$, the
proposed shifts and their exact branch totals. These are additive
tests, retaining the original reference box as in \eqref{eq:stat}.
If $a_j=0$ the unique choice is zero.

Record each internal step changing pieces once, with its mask of
crossed coordinates. Let $k_p$ be the number on path $p$, $k$ their
sum and $k_\perp$ the number crossing a face in some coordinate
$j>1$. The sum of the coordinate crossing counts upper bounds the
size of their union. Thus
\[
 k\le bd\,m/W,\qquad
 k_\perp\le \min(bd\,m,V)/W.
\]
Enforce both caps on guesses. Every restriction of a qualifying
tuple has $\sum_{j>1}a_j\le V$.

\begin{lemma}[Gluing without a clock]\label{lem:untimed}
For each path specify the interleaving of its inherited and new
events. The pieces determine the parent word uniquely. The lengths
required of the pieces satisfy
\[
 \sum_Q\ell_{p,Q}=\ell_p+k_p,\qquad 0\le\ell_{p,Q}\le\ell_p .
\]
\end{lemma}
\begin{proof}
Follow the merged events from the initial piece or absence as in
Lemma~\ref{lem:glue}, checking the mask, directions and endpoints.
A cut step gives one exit and one entry in distinct pieces. Each
other letter survives in exactly one piece. This proves the lengths.

To invert, before each merged event consume the entire internal
run of the current piece, if present, up to its next boundary
event. No absent piece has an internal step. Consume an inherited
event singly or a new exit and entry together. Require occupancy
to agree, charge only the departing transition and after the last
event consume the final internal run. Exhaustion of all words and
lists leaves no choice of where to place idle time.
\end{proof}

Allocate these length sums with the other targets in
\eqref{eq:convolution}, enforcing the individual caps. In each
$Q$ split path $p$ after $\lfloor\ell_{p,Q}/2\rfloor$ letters.
Enumerate its prefix event count, midpoint and subtotals.
Require exact consumption of both projected event subwords.
As in Theorem~\ref{thm:mod}, each derivation is unique, with
largest child length at most $\lceil m/2\rceil$. Use the same
root tape comparison. Root words have no deletions.

\subsection{Storage of the interleaving and positions}

Let $r$ be the total number of inherited events in the call.
Encode $x\ge0$ in canonical binary (one bit for zero) prefixed by
its unary length and a terminator. This costs $O(\log x)$ bits.
Index signed differences in the order $0,-1,1,-2,2,\ldots$.

\begin{itemize}
\item Before each new event record the number of inherited events
since the last new event or the start of that path. The suffix is forced.
The $k$ gaps have sum at most $r$, hence cost $O(k\log(r/k))$
bits, zero if $k=0$. Indeed for $k>0$ the arithmetic mean of
$\max\{2,x_i\}$ for gaps $x_i$ is at most $2+r/k$, at most
twice $\max\{2,r/k\}$. Apply the arithmetic--geometric mean
inequality before taking the ordinary binary logarithm.
\item Pay $O(\Lambda)$ bits in full for each of the $k_\perp$
events. For any other new crossing, the current piece and direction
give the departure coordinate on axis one. The displacement,
mask and outgoing state take constant space per event.
\item In the latter subsequence, for each path store the first
transverse departure coordinates and outgoing input positions
absolutely and the rest by successive differences. Their total
absolute difference is at most $V$ by the triangle inequality
along the full root paths, including excursions omitted from this
call. The samples for each coordinate are chronologically ordered.
The cost is $O(\Lambda+k\log(V/k))$ with the same
zero convention.
\end{itemize}

Enumerate counts first, then canonical strings within the bounds,
rounding up and allowing fixed constant factors. Reject malformed
codes, excess gaps or differences and trailing bits. Cap decoded
fields at their first out-of-range value, even on rejected guesses. The guards can
prune isolated local histories, but every qualifying root tuple
passes at all descendants by the full-path variation bound. Every
surviving derivation glues to a tuple of the prescribed variation.

An inherited word is accessed by rank. Store the start rank and
length of each subword chosen at bisection. To read a projected
event rescan the parent's merge, filter by incidence and restrict
to the prescribed ranks. A scan starts from the initial descriptor
and tracks the occupied piece, previous samples, counters and
positions. Queries made by this scan go strictly to older generations.
There are $O(\Lambda)$ suspended scans of $O(\Lambda)$ bits each.
No inherited list is copied.

\begin{proof}[Space bound for Theorem~\ref{thm:motion}]
Write $B=T^\alpha/\lambda^{1/(d+1)}$ and $F=B\lambda$.
On a chain the maximum lengths $m_j$ satisfy
$m_j\le\lceil T/2^j\rceil$. Hence at nonbase depths
$k_j\le K_j=C B 2^{-\alpha j}$ for a fixed sufficiently large $C$.
An event has at most one descendant copy in a given piece, so
$r_j\le\sum_{i<j}k_i=O(B)$ even on rejected branches.

For the estimate only, append zero gaps and differences to
reach $\lceil K_j\rceil$ samples per coordinate. When $k_j>0$
this is at most $2K_j$, so the same mean bound gives gap cost
$O(K_j\log(r_j/K_j))$. The gap costs therefore sum to
$O(B\sum_j 2^{-\alpha j}(1+j))=O(B)$. For differences use
\[
 \log(V/K_j)\le O(1)+\alpha j+\log(V/S)
                         +\tfrac1{d+1}\log\lambda .
\]
Their summed cost is $O(B\lambda+\Lambda^2)=O(F)$.

If $V\le T^{(1+\alpha)/2}$ the full transverse records cost
\[
 O\left(\Lambda\sum_j\frac{\min(m_j,V)}{m_j^{1/(d+1)}}\right)
 =O(\Lambda V^\alpha)=O(F).
\]
For $V>0$ split the sum at $V$. Above it the summands grow
geometrically toward the last such scale, and below it they
decrease geometrically. A nonbase length decreases by a factor
at most $2/3$ at each split. The case $V=0$ is empty.
For $V>T^{(1+\alpha)/2}$ we have $\lambda=\Omega(\Lambda)$
and the alternative bound $O(\Lambda\sum_j k_j)=O(F)$ suffices.

The tapes cost $O(\sum_j (m_j\lambda)^\alpha)=O(F)$.
Length and slice fields fit the $O(\Lambda^5)$ allowance of
Section~\ref{sec:space}. Section~\ref{sec:arithmetic}
applies to the restricted sum. Finally on the line one
can drop the budget, take $\lambda=\lceil\log |x|\rceil$ and
store each input position in $\lambda+2$ bits to cover the
endmarkers. There are no transverse records. This proves the input length variant.
\end{proof}

\subsection{A limitation of explicit records}\label{sec:rank}

Let $W$ and $T/W$ grow, the latter polynomially in $T$.
One accepting state suffices with labels for individual moves,
stays, a marker write and a test. Moves and stays preserve data.
On the line start the input head at the left endmarker with at
least $W$ available positions. Disable left moves there.

Walk from zero to $W$ on axis one, mark that cell and return.
Use $k=\lfloor(T-2W-1)/(6W)\rfloor$ rounds and pad by stays.
In each round choose $0\le a<W$. Spend $W$ steps moving the
input head right $a$ times and waiting. Walk to $W$, spend
$W$ steps moving the input head left $a$ times, testing for the
endmarker and waiting, then return and wait $2W$ steps.
For $d\ge2$ replace the input head by motion from zero to $-a$
and back on axis two, testing the unique marker instead.

Every axial shift is crossed twice in setup and twice per round.
Transverse counts are sums of twice the indicators of suffixes
$[W-a,W)$. Thus $C_u\le4k+2\le T/W$ for the scalar grid.
Its selector and the separate selectors all choose zero, since
each prefix average is at most the global average.

Only two pieces are visited, with fixed crossing times. Index
left label strings by the $k$ outward choices and right strings
by independent reset lengths. At the first disagreement the
reset passes the endmarker or fails its test, or misses the
marker. The compatibility matrix is $I_{W^k}$. Over any field
each product of a left and a right function has rank at most
one, so at least $W^k$ products are needed. A fixed-width
lossless record costs at least $k\log W$ bits even without times.
This gives no space lower bound for the scalar sum.

\section{Log-free bounds by packet routing}\label{sec:packets}
Put $K=\lceil S/\sqrt{\Lambda}\rceil$ and $s=K\Lambda$, so
$\log s=\Theta(\Lambda)$ and $s/\sqrt{\log s}=\Theta(S)$.
Cut time at $\lfloor iT/K\rfloor$ into $K$ epochs. Use a persistent
track and an optional scratch track. Require scratch blank initially
and at each epoch end. A packet comprises $\Lambda$ consecutive persistent
cells along axis one starting at a multiple of $\Lambda$, with
other coordinates fixed. Address and contents take $O(\Lambda)$ bits.

Given control, scanned input and scratch symbols, call a label
\emph{transparent} only if it is legal for every persistent symbol,
preserves that symbol and has identical weight, motion, scratch
update and next state for all such symbols. Fix this classification
using only the given data and label. Let $k_{ip}$ count the distinct
packets with nontransparent departures on path $p$ in epoch $i$.

\begin{theorem}[Sparse access]\label{thm:packets}
Fix integers $a\ge3$ and $C\ge1$. The modular and bit queries of
Theorem~\ref{thm:tuple}, restricted to the scratch condition and
\begin{equation}\label{eq:sparse}
 \sum_{i,p} k_{ip}\le CK,\qquad
 \max_{i,p} \Lambda k_{ip}\le C s^{1-1/a},
\end{equation}
use $O(T^\alpha)$ space, including for distinct initial tapes as
in Section~\ref{sec:model}.
\end{theorem}

For $d\ge2$ the individual bound holds for large enough $C$ by
the epoch length, since $T^{1/(d+1)}\Lambda^{3/2}=O(s^{2/3})$.
On the line it is a separate condition.

\subsection{Two ingredients}

A network sums over edge bits the product of vertex functions
of the incident bits in port order. Cruz~\cite[Definition~2.1]{Cruz}
assumes logarithmic degree and logarithmic-space evaluation.
Ben Daniel~\cite[Lemmas~8--9]{BenDaniel} charges a table workspace
once over admissible primes. We track degree in Cruz's division-free
construction, deriving its identities in Appendix~\ref{sec:rectangles}.

\begin{lemma}[Contraction with local subroutines]\label{lem:cruz}
Given binary $s\ge2$, consider loopless networks with $M=O(s)$
edges, possibly parallel, polynomially many vertices and maximum
degree $\Delta$ (set $\Delta=1$ for an edgeless network).
From a read-only description of polynomial length
in $s$, assume deterministic logarithmic-space access to incidences,
port orders and duplicate-free enumeration of $O(\log s)$-bit
vertex and edge names. Take a commutative ring with identity,
$O(\log s)$-bit elements and logarithmic-space constants and
operations. Suppose one deterministic evaluator, given the
description, vertex name and read-only incident string, returns
the vertex value on every incident string in $A(s)$ work bits.
All algorithms are uniform. Beyond the description, computation
of the network value needs
\[
 O\left(\frac{s}{\sqrt{\log(s/\Delta)}}+A(s)\right)
\]
work bits. This is $O(s/\sqrt{\log s}+A(s))$ when
$\Delta=O(s^{1-1/a})$ for any fixed $a\ge3$.
\end{lemma}
\begin{proof}
Multiply isolated factors separately, stopping if $M=0$.
Compute $\Delta$ by scans. Choose the largest power of two $h_*$
for which $q_*=2^{h_*}$ satisfies
$q_*^3\le s$ and $q_*\Delta\le s$. If none exists the
logarithm is bounded and direct enumeration suffices. Otherwise
$h_*=\Theta(\log(s/\Delta))$ by maximality.
Put $F=s/\sqrt{h_*}$. In particular $\Delta\le s/q_*\le F$.

\topic{Starting clique.}
Use the construction of~\cite[Lemma~4.3]{Cruz} at this new size.
Put $k=q_*/2$. Group nonisolated vertices in name order by the
zero-based rank of their first port in the concatenated port lists,
divided by $\lceil 2M/k\rceil$ and rounded down. Each of the $k$
bins has $d_i\le\lceil2M/k\rceil+\Delta$ ports. Subdivide each
edge by an equality test. For each unordered bin pair $i,j$,
distribute its $m_{ij}$ tests cyclically in edge order among $k$
additional bins. The number of bits shared by bin $i$ and test
bin $t$ is at most
\[
 \sum_{j\ne i}\lceil m_{ij}/k\rceil+2\lceil m_{ii}/k\rceil
 \le d_i/k+k+1=O(s/q_*^2).
\]
An internal edge uses two distinct half-edges. Equality gives a
unique extension per edge bit. Order shared bits by edge and then
endpoint name. Counting earlier edges of the same bin pair and
then earlier half-edges of the resulting pair of bins recovers
every port position by a constant nesting of logarithmic-space scans.

For each pair $u<v$ with $b$ shared bits, use a label of two
multisets in increasing and decreasing directions. Type $i$
weighs $i+1$. Require at both ends exactly one request of
each type $0,\ldots,b-1$ across the multisets and no others.
Membership in the first multiset encodes one. Equal weight
alone would admit three type-zero requests for two bits.
The pair budget $a_{uv}=b(b+1)/2$ is exact, zero on unused pairs.
Thus $\Phi_*=(q_*-1)^2\sum_{u<v}a_{uv}=O(s^2)$.
Tables multiply the indicated vertex values or equality tests.

\topic{Reducing the clique.}
A node now holds a table indexed by its incident labels, and the
clique value sums the product of tables over one label of the
prescribed weight on each unordered pair. Equivalently, give each
end its own copy and multiply by the indicator that the copies
agree. Use increasing endpoint order for both copies. Only for a
local view do we put outgoing requests first, reversing the
multisets at the higher endpoint.

Write $\Phi_h=(q-1)^2\sum_{u<v}a_{uv}$ at name length $h$,
where $q=2^h$. For $h>1$ arrange the nodes in row-major order
in a $g\times g$ square with $g=2^{h/2}$. Every pair in distinct
rows and columns is a diagonal of exactly one rectangle.
For each rectangle $R$ with diagonal budgets summing to $H_R$,
replace its two agreement indicators by the sum of signed
coefficients $\Pi_{k_R}$ over even $|k_R|\le2H_R$.
Appendix~\ref{sec:rectangles} derives this identity and the two
factorizations below from the routing rules of~\cite{Cruz}.

Fix the whole grade vector. Merge the nodes in each row into
one node, or do so in each column. Write $\epsilon=1$ for rows
and $-1$ for columns. Each rectangle couples two merged nodes
through one ordered message of weight at most
$H_R+\epsilon k_R/2$. For a split $|c_R|\le3H_R$, the two
factors have grades $\epsilon k_R-c_R$ and $c_R$.
A pair of merged nodes shares a bundle of $g$ carried labels
(from common positions in the two rows or columns) and one
message for each of the $\binom g2$ rectangles between them.
List carried positions first and position pairs second, each in
lexicographic order.

For one fixed split vector a merged table sums over the old
label copies held by its constituent nodes. Check equality within
the group and with every carried label. Multiply one old entry
per constituent node and the appropriate half-routing factor for
each incident rectangle, then sum the products. Both ends read
the same ordered message. These are all the factors, since each
old pair is internal, carried or diagonal. Thus summing the new
clique values over splits recovers the term for this grade vector.
Choose the orientation \emph{before} summing splits. Individual
splits need not agree across orientations.

\topic{Packing and potential.}
Put $L=1+g+\binom g2$. In slot $1\le j<L$, map type $i$ to
$Li+j$ in the same multiset. The packed budget is $L$ times
the sum of slot bounds. Since $Li+j+1\le L(i+1)$, type zero
in the first multiset pads uniquely to that exact weight.
Give invalid packed arguments value zero. Reject all other
multiples of $L$, filter by residue and divide to recover
each slot. Check carried weights exactly and message bounds
separately. This decoding is in global pair order.

In the two candidate merges combined, a horizontal or vertical
budget is carried once, and the two bounds for each rectangle
sum to $2H_R$. Thus
\[
 \Phi_{\rm row}+\Phi_{\rm col}
 \le 2L(g-1)^2\sum_{u<v}a_{uv}\le\Phi_h,
 \qquad 2L\le(g+1)^2 .
\]
Choose the smaller potential, with rows on ties. Recurse on the
chosen clique and add over all grade and split vectors.
Each merge halves $h$ and at least halves the potential, so
$\Phi_h\le(h/h_*)\Phi_*$ on every branch. At $h=1$ sum the
product of the two entries over one shared label.

\topic{Live data.}
In a depth-first traversal the budgets, grades, splits and
orientations together occupy $O(q_*^2\log s\log h_*)=o(F)$ bits since $q_*^3\le s$.
Indeed each level has fewer than $q_*^2$ rectangles and the
potential bounds every budget and absolute grade by $O(s^2)$.
Appendix~\ref{sec:rectangles} gives fixed-length $O(\sqrt u)$-bit
codes for labels of budget $u$ with logarithmic-space access.
Enumerate codes in place, rejecting noncodes and wrong weights.
The last shared label costs $O(\sqrt{\Phi_*/h_*})=O(F)$.
A merged entry retains at most $g(q-1)$ copies of total budget
at most $2\Phi_h/(q-1)^2$, counting both ends. Cauchy--Schwarz
bounds their code length by
\[
 O\left(\sqrt{g(q-1)\,2\Phi_h/(q-1)^2}\right)
   =O\left(F\sqrt h\,2^{-h/4}\right).
\]
There is one such frame per active merge and the bound is
summable over $h=2,4,8,\ldots$. Evaluate factors serially.
A half-routing has weight $W\le3H_R\le6\Phi_h/(q-1)^2$.
Its additional space is $O(\sqrt W+\log^2 s)=O(F)$ by
Appendix~\ref{sec:rectangles}. The remaining indices and ring
accumulators use $O(\log s)$ bits per merge.

\topic{Leaf access.}
Each old entry reads its own slice of the retained copy strings
by prefix sums of code lengths. At a starting table stream
vertices in order. Recover each port bit from the first global
multiset by the scans above. Fill one buffer of at most $\Delta$
bits in port order, call the evaluator, multiply its answer and
reuse all scratch. Test bins compare paired bits directly.
The evaluator is called only at a leaf, so its space adds once.
\end{proof}

\begin{lemma}[Deterministic routing]\label{lem:sort}
A list of $N$ records of $O(\Lambda)$ bits can be sorted using
$O(N\Lambda)$ Boolean wires and deterministic sort gates on
$O(N^{9/16})$ records, with logspace-accessible wiring.
\end{lemma}
\begin{proof}
For $N=0$ omit the sorter, and for bounded $N>0$ sort directly.
Otherwise use two levels of Leighton's columnsort as described
in~\cite{Columnsort}. Pad to a power of two with fixed sentinels.
On $n=2^a$ positions use $c=2^{\lfloor a/4\rfloor}$ consecutive
columns of height $r=n/c$. For large enough $n$, $c$ divides $r$,
$r$ is even and $r\ge2c^2$. Sort the columns. Next sort the
subsequences of flat indices congruent modulo $c$, returning their
sorted contents to the same index sets in order. Sort the columns
again. Finally sort blocks of height $r$ shifted by $r/2$, using
half-blocks at both ends.

For binary keys each first-stage column has a zero prefix.
It contributes counts differing by at most one to the residue
classes. After the second stage the zero counts of those classes
differ by at most $c$. Hence the flat list is a zero prefix and a
one suffix with an intervening interval of at most $c^2\le r/2$
positions. If it lies within one column the third stage finishes.
If it straddles a boundary the third stage confines any remaining
disorder to that same interval, now covered by one shifted block.
Thresholding commutes with sorting, proving the result for all keys.

Repeat this construction inside each stage once, stopping at direct
gates of size $O((n^{3/4})^{3/4})$. There are at most sixteen
layers, each using $O(N)$ word connections. The wiring uses index
arithmetic. Sort full records lexicographically with the intended
keys first, so each gate has exactly one output list.
\end{proof}

\subsection{A common network for both packet bounds}\label{sec:router}

Use $E=O(K)$ nonempty epochs of length $m=O(T/\Lambda)$ with
logspace-computable boundaries, as above. Enumerate the lengths
$n_{ip}$ of the record lists in delimited unary in $O(K)$ bits,
checking $\sum n_{ip}\le CK$ and $\Lambda\max n_{ip}\le Cs^{1-1/a}$
before allocation. For each trial construct the following network.

\topic{Epoch vertices.}
Join consecutive epochs by their common control and head descriptor.
Enforce initial data and the joint terminal descriptor test.
Each epoch vertex checks both descriptors and all $n_{ip}$ records
before using them. Require strict key order, canonical fields,
valid roles, indices and packet addresses meeting the root box,
with exterior cells blank. Each record costs $O(\Lambda)$ bits.

Sum compatible local paths by Sections~\ref{sec:local}--\ref{sec:space}
using the supplied start descriptor, original box and $\Lambda$.
Reject moves leaving that box. Read initial symbols, permitted
final symbols and departure checks by logarithmic-space scans of
the description and incident bits, with the local mask below
when applicable. Enumerate final restrictions piecewise and
handle one step directly. The cost excluding the mask is
$O((m\Lambda)^\alpha+\Lambda^5)=O(S)$.

\topic{Comparison.}
After Lemma~\ref{lem:sort}, scan the sorted records by a deterministic
chain with $O(\Lambda)$-bit states. Fix all padding, unused fields
and initial states. Check the last pending group. For terminal
comparison fill in missing paths with their own initial packets.
Compare unreported addresses by scanning all gaps, including
prefix and suffix, or the whole box for an empty stream. Retain
an isolated check vertex if necessary. The polynomial address
range requires only logarithmic counters.

\topic{Cost.}
The network description, including charged auxiliary strings,
has polynomial length in $s$. Scans of the counts and sort
indices recover wiring in logspace by stage, path, epoch, record
and bit, independently of addresses. There are
$O((E+\sum n_{ip})\Lambda)=O(s)$ edges. Epoch, sort and scan
degrees are respectively $O(s^{1-1/a})$,
$O(K^{9/16}\Lambda)=O(s^{2/3})$ and $O(\Lambda)$.
A sort gate can check its output in space linear in its degree.
Reject malformed fields before indexing on every incident string.
Apply Lemma~\ref{lem:cruz} over $\OK/M\OK$ with $A=O(S)$, summing
serially over counts, then use Section~\ref{sec:arithmetic}.

\begin{proof}[Proof of Theorem~\ref{thm:packets}]
Use $n_{ip}=k_{ip}$. Require distinct packets in address order,
each with the correct path and epoch and both endpoint values. For list $P$
initialize scratch blank and require it blank at the end. Reject
nonblank initial scratch by a root scan. Use
the reported endpoints on $P$ and dummy blanks elsewhere.
Forbid nontransparent steps off $P$ at departure. A transparent
step preserves the real persistent symbol and has the same
effect on everything else regardless of that symbol.

Let $Z_D$ impose the additional prohibition of nontransparent
steps on $D\subseteq P$, keeping the endpoint tests. Return
$\sum_{D\subseteq P}(-1)^{|D|}Z_D$ using one $O(K)$-bit mask.
A history missing $j$ listed packets has coefficient $(1-1)^j$,
equal to one only for $j=0$.

Sort by address, path and epoch. At each address and path compare
each old value with the preceding new value, starting from the
true initial packet. Compare final contents across paths as above.
Induction on epochs now gives the true symbol at every
nontransparent step. Conversely a qualifying history fixes all
counts, records, descriptors and deterministic wires. After the
subset cancellation its weight occurs once.
\end{proof}

\topic{Scope.}
In the line example of Section~\ref{sec:rank} remove the marker-write
label and replace that setup step by a stay. The test only reads
the input endmarker. All labels of this machine are transparent,
so \eqref{eq:sparse} holds on every history, even though the same
identity submatrix occurs. Choosing $a=W-1$ repeatedly gives
linear input-head motion. Conversely, a monotone walk changing a
work symbol at each step on the line without input heads has
$v=0$ and at least $\Omega(T/\Lambda)$ packet occurrences when
the whole tape is persistent. Thus neither condition implies the
other for this representation.

\subsection{Dense access with few exceptional transfers}\label{sec:handoff}
Use the entire alphabet with no access or scratch restriction.
Fix $E\le CK$ epochs as in Section~\ref{sec:router}, of length
at most $CT/\Lambda$. Each path must depart only in packets
eligible for its epoch. Among packets meeting the root box,
either prescribe eligibility by a logarithmic-space test on the
original data or, when $E\Lambda=O(S)$, take those meeting the
smallest axis-parallel box containing that path's departures
in the epoch.

For each packet and path link consecutive eligible epochs.
Predict the earlier epoch's final packet in logarithmic space
from the original data, the link (address, path and epochs)
and the box list if used. A mismatch costs one record at each
end. For $b>1$ also charge one terminal record at last eligibility
if final contents differ from that path's initial packet.
Never-eligible packets remain unchanged. Let $r_{ip}$ count
records for epoch $i$ of path $p$.

\begin{theorem}[Predicted transfers]\label{thm:handoff}
Fix an integer $a\ge3$ and a positive integer $C$. The modular
and bit queries of Theorem~\ref{thm:tuple} on the histories just
described use $O(S)$ space under the bounds
\begin{equation}\label{eq:handoff}
 \sum_{i,p}r_{ip}\le CK,\qquad
 \max_{i,p}\Lambda r_{ip}\le C s^{1-1/a}.
\end{equation}
The eligibility rule, time partition and prediction algorithm
are fixed before forming the sum. Their original data consist
only of $x,T$ and the initialization strings. Neither the query
index nor the reconstruction modulus is available to them.
\end{theorem}

\begin{proof}
Use Section~\ref{sec:router} with $n_{ip}=r_{ip}$. For adaptive
boxes enumerate one canonical list of nonempty root subboxes
in $O(E\Lambda)$ bits per trial. All membership and prediction
procedures must be total on syntactically valid trials, even
unattainable ones. Reject noncanonical predictions. Require departures
inside each proposed box and attainment of every coordinate
extremum. Count departures on the $2d$ faces by extra additive
statistics and sum over positive exact totals. Coincident faces
cause no ambiguity. Thus only one box list survives per history.

\topic{Local conditions.}
An internal key gives packet, path and both ends of a link,
with one record per role (sender or receiver) when reported.
A terminal key gives packet and path. Each epoch vertex
checks that the path is its own. A sender at $i$ must name $(i,j)$ with $j$
the next eligible epoch. A receiver at $j$ must verify $i$ is its
predecessor. Only the last eligible vertex may emit a terminal
record, and only for $b>1$. Reject every other role, ineligible
address or duplicate. Find neighbors by scans in $O(\Lambda)$ bits. A report contains the actual packet value,
which must differ from its default. For links the default is
the prediction, for terminal data the path's initial value.
\begin{itemize}
\item On first eligibility use the true initial packet. Otherwise
use the incoming value, taking its default in the absence of a record.
\item With a successor require the outgoing value, again defaulting
on absence. At last eligibility leave the final value free for
$b=1$. For $b>1$ require the terminal value or its default.
\item Use blanks at both ends for ineligible packets and forbid
departures there. Arrival alone performs no tape operation.
\end{itemize}

\topic{Consistency.}
Sort internal keys first. Each present key must occur exactly
twice with equal values and opposite roles. An absent key has
the same prediction at both ends. For $b>1$ sort terminal keys
by address and path and perform the terminal comparison including
all gaps, even for an empty terminal stream. Only terminal keys
interrupt this gap scan. An internal report never certifies final
agreement.

Induct along each packet's eligible epochs. Its first input is
correct, each matched link carries the correct output forward,
and skipped epochs cannot change it. Thus the local dummy blanks
never affect a performed transition. The boundary descriptors
then reconstruct the history, with final equality when required.
Conversely a qualifying history fixes every record, since defaults
cannot be reported. No list of eligible links is stored. The common
network bound applies.
\end{proof}

\topic{Example.}
On the line write a nonblank symbol and move both the work head
and a read-only input head right at every step on a length-$T$
input. Use $b=1$ and blank predictions. With $E=\Lambda$ nearly
equal epochs and exact boxes, at most one packet straddles each
boundary, giving $O(\Lambda)$ records and at most two per epoch.
Yet $v=T$, and a fully persistent tape has $\Omega(T/\Lambda)$
nontransparent packet occurrences.

Instead take $K$ epochs whose lengths differ by at most one. Prescribe each
departure interval's packets plus the preceding departure's
packet if any. For large $T$ every epoch exceeds two packets.
Successive sets share one packet and nonsuccessive sets are
disjoint. The $2(K-1)$ reports occupy $\Theta(S\sqrt\Lambda)$
bits as fixed-width lists. This cost depends on the representation.

\begin{corollary}[Concentrated lists]\label{cor:excess}
In Theorems~\ref{thm:packets} and~\ref{thm:handoff} retain the
total record bound but write $n_{ip}$ for the corresponding
list lengths. The individual bound can be replaced by
\[
  \Lambda\sum_{i,p}\max(0,n_{ip}-D)\le CS,\qquad
  D=\lfloor C s^{1-1/a}/\Lambda\rfloor .
\]
\end{corollary}
\begin{proof}
For fixed counts enumerate the suffix after the first $D$
records of each list, in all using $O(S)$ bits. Supply the suffix
to the epoch evaluator as part of its read-only description,
and to the sorting circuit by separate unary constraints fixing
the corresponding input bits. Check the original full list,
including strict order across the join. The subset mask in
Theorem~\ref{thm:packets} still uses at most $CK$ bits. Each
complete list has exactly one such split. Only the first $D$
records contribute to the degree of the epoch vertex. The total
wire bound is unchanged, so Lemma~\ref{lem:cruz} applies.
\end{proof}

\topic{Quantum applications.}
Each log-free theorem must retain the entire required sum
in \eqref{eq:pair} to give the corresponding quantum bound.
It suffices that every relevant pair from every required basis
input meet the stated conditions, including any terminal records.
An expectation bound alone is insufficient. The trace stack
still adds $O(q\log q)$ bits.

\section{What would a log-free bound imply?}\label{sec:transfer}
\begin{theorem}[Blocked transfer]\label{thm:transfer}
For every fixed ordinary multitape nondeterministic machine and
fixed $d$, there is a logspace transformation from its accepting
count queries at $t\ge\max(2,|x|)$ to those of a fixed machine
of Theorem~\ref{thm:count} with one writable head and cap
\[
             T'=\Theta(t^{1+1/d}/\log t).
\]
The transformation preserves the number of accepting labelled
paths. Consequently an unrestricted $O(T^\alpha)$ bound for
count bits would give ordinary multitape counting in
$O(t/(\log t)^\alpha)$ work bits. The same implication holds
for count positivity.
\end{theorem}
\begin{proof}
Use one track per ordinary one-dimensional work tape with one
head per tape. Choose a constant base $B$ encoding its symbols.
Set $D=\lceil(8t+1)^{1/d}\rceil$ and take $k$ maximal with
$B^{4k}\le D$. For large $t$, $k=\Theta(\log t)$, $2k+1<D$ and
$kB^{2k+1}=O(D)$. For smaller $t$ set $k=1$ and simulate in finite control.

Supply a marked copy of $x$, a unary clock through $t$ and
endmarked rulers $0,\ldots,D-1$ and $0,\ldots,k$.
Independently moving read-only heads implement counters in
$O(t)$ initialization time. Encode cell $i$ by the base-$D$
digits of $i\bmod D^d$, low digit first, injective on
$[-t-k,t+k]$. Keep each head's center address on $d$ ruler
heads initially at zero. For a one-sided tape flag the all-zero
address in the scratch copy and leave negative cells untouched.

\topic{Window transport.}
A counter $z$ holds up to $2k+1$ digits. Push $a$ by transferring
$z$ to an empty spare at $B$ units per decrement, adding $a$,
and exchanging roles. Pop by transferring one unit per $B$
decrements, retaining the remainder in control. Count the two
halves separately on a short ruler to preserve leading zeros.
Values stay below $B^{2k+1}\le D$. Filling or emptying a window
costs $O(kB^{2k+1})=O(D)$ steps.

Decrement the center address $k$ times. Walk from the physical
origin to that address by transferring each digit to a spare head,
one work move per unit. The spares become the active digits.
Traverse the window in increasing order with carries, moving
the work head accordingly, including sweeps to zero at wraps.
Transfer digits to spares again on returning to the origin,
retaining the last address. Subtract $k$ to restore the center.
Transit preserves all data. Each monotone run of fewer than $D$
unit increments or decrements wraps each digit at most once.
Thus each visit costs $O_d(D)$ even across a wrap.

\topic{Simulation.}
Push each window in increasing order and pop into scratch in
reverse order near the origin. Mark ends, center and head.
Simulate up to $k$ steps, stopping at clock position $t$.
For each step scan the scratch windows, choose one source label,
write and move the markers and simulated input heads.
The heads remain in their windows and the scans cost
$O(k^2)=O(D)$ per batch. Push the updated windows right to left
and pop into the physical tracks left to right at the old centers.
Update each restored address by the net displacement of its
marker in one monotone run. Clear scratch.

Test the final control. Dead branches cannot accept. Only source
labels branch, even for coincident effects. Unique idle loops fill
$T'=C(t+D\lceil t/k\rceil)$ for sufficiently large fixed $C$.
The simulator never reads this external cap. Integer comparisons
generate the parameters and each virtual input symbol in
$O(\log t)$ space. Pass through the bit index and use
$(1+1/d)\alpha=1$.
\end{proof}

At $d=1$ this consequence matches the multitape order
in~\cite{Cruz,BenDaniel}. At $d=2$ it gives $O(t/\log^{2/3}t)$.
A log-free bound for every fixed $d$ would give
$O_\eta(t/\log^{1-\eta}t)$ for each fixed $0<\eta<1$, without a
uniform endpoint at $\eta=0$. Our unrestricted bound yields $O(t)$.
The reduction guarantees none of the restrictions in
Sections~\ref{sec:motion}--\ref{sec:packets}.

A power saving $O(T^{\alpha-\varepsilon})$ for $0<\varepsilon<\alpha$
would instead give $O(t^{1-(1+1/d)\varepsilon})$ multitape space.
Scanning the $O(t)$ count bits then decides positivity as well.
For the implications of such a saving for Weak ETH see
\cite[Proposition~21]{BenDaniel} and~\cite{WeakETH}.
Neither the upper bounds nor the transfer assumes a hypothesis.

\section{The remaining logarithm}\label{sec:open}

\subsection{An obstruction to predicting packet contents}

\begin{lemma}[Repeated sweeps]\label{lem:sweeps}
For one fixed machine and prescribed walk at each large $T$,
with input and initial data fixed before the filling,
any family of at most $2^{O(S)}$ schemes (partitions, eligible sets
and predictions as in Theorem~\ref{thm:handoff}, with fixed length
constant $C$) admits a filling forcing $\Omega(S\sqrt{\Lambda})$
records for every scheme covering the walk.
\end{lemma}
\begin{proof}
Put $P=\Lambda\lfloor S/\sqrt{\Lambda}\rfloor$ and
$L=\lceil CT/\Lambda\rceil$, so $P=\Theta(S\sqrt{\Lambda})=o(L)$.
Fill $P$ cells from zero along axis one with arbitrary bits,
then sweep back and forth testing and preserving each bit. A fixed
machine allows both writes, both guarded tests, unit moves and
stays. Fix all motions, including turns, and vary only the bits
and matching labels. Advance an input head on $T$ unary symbols,
so $v=T$.

Take $\Theta(\Lambda)$ disjoint post-initialization windows of
$4L$ steps. Each filled packet has departures in the first
and last $L$ steps, necessarily in different epochs. Select
the link from the epoch of its first departure in the window
to the next eligible epoch. The sender ends inside the window,
so different windows select different links. Their values are
unchanged.

For a fixed scheme and window the predictions on the $n=P/\Lambda$
selected links form a fixed string of $n$ packets. The number of
binary fillings disagreeing in at most $n/2$ packets is at most
\[
  \sum_{j\le n/2}\binom nj 2^{j\Lambda}
     \le 2^{n+P/2}.
\]
This bound also holds for predictions outside the binary alphabet.
Even after multiplying by the number of schemes and windows the
bound is less than $2^P$ for large $T$, since $S+n+\log\Lambda=o(P)$.
Choose a filling outside this union. Every eligible scheme then
misses more than half the selected packets in every window,
forcing $\Omega(n\Lambda)=\Omega(P)$ records. This exceeds
$CK$ by an unbounded factor. The same sweeps use all $n$ packets
nontransparently in each window, so they also violate the total
in \eqref{eq:sparse} with a fully persistent tape. Indeed the
$K$ nearly equal epochs are shorter than $L$ for large $T$, and
one can use a sweep in the middle $2L$ steps of each window to obtain disjoint
epoch sets.
\end{proof}

This argument charges a full packet per prediction error.
It leaves open the possibility of reusing values computed elsewhere.

\subsection{The cost of cutting a dense sweep}

On the line make $H$ alternating sweeps of $P$ cells with
$N=PH$ steps, staying at the end for each turn. Take
$P=\Theta(\sqrt{N\log N})$ and $H=\Theta(\sqrt{N/\log N})$.
Link successive sweeps at each cell by one tape bit and adjacent
visits within a sweep by $w=\lceil\log N\rceil$ descriptor
bits. Omit the turn links.

Partition the visits arbitrarily into pieces of at most
$A$ visits. A piece of size $a$ meeting $h$ rows and $p$ columns
has $hp\ge a$. Each row meeting $j$ pieces has at least $j-1$
horizontal cut edges, and each column has the analogous property.
Thus the number of interpiece bits is at least
\[
 \sum_{\text{pieces}}(wh+p)-wH-P
 \ \ge\ 2\sqrt w\sum_{\text{pieces}}\sqrt a-wH-P
 \ \ge\ 2N\sqrt{w/A}-wH-P .
\]
At $A=\Theta(N/\log N)$ even disconnected pieces require
$\Omega(\sqrt N\log N)$ interpiece bits. This is the scale of $A$
at which Section~\ref{sec:space} guarantees $O(\sqrt N)$ local
space for a time interval. Even granting such a local bound for
each piece, Lemma~\ref{lem:cruz} applied to this wire count does
not certify $O(\sqrt N)$ space. Both obstructions concern specified
encodings. The unrestricted $O(T^{d/(d+1)})$ question remains open.

\appendix
\section{Work tapes with polynomial ball growth}\label{sec:graph}

Use Section~\ref{sec:model} on a fixed rooted undirected graph
with boundedly many named ports (cf.~\cite{daCunha} for Cayley
tapes). A step stays or follows a port, with no transition on a
missing port. The head starts at $o$ and initial data are blank
outside the closed ball $X=B(o,T)$. In $\poly(\log T)$ space
from $T$, require the root name, duplicate-free enumeration of
$B(o,4T)$ by $O(\log T)$-bit names, and port queries in this
induced graph. Use these names for initial data and final tests.

\begin{theorem}[Graph tapes]\label{thm:graph}
Suppose $|B(v,r)|\le C r^D$ for all vertices and integers $r\ge1$,
with fixed integer $D\ge1$. Put $\gamma=D/(D+1)$. The weighted
queries of Theorem~\ref{thm:tuple} take space $O((T\log^2 T)^\gamma)$,
improving to $O((T\log T)^\gamma)$ if the graph metric is doubling,
i.e., each ball is covered by a constant number of balls of half
the radius. Theorem~\ref{thm:quantum} holds with these substitutions
and the same witness surcharge for distinct logspace-indexable
witness cells in $X$.
\end{theorem}
\begin{proof}
Put $L=1$ in the doubling case and $L=\Lambda$ otherwise, with
$\Lambda=\lceil\log T\rceil$. At each dyadic scale
$1\le W\le T$ we construct a polynomial-size indexed family of
partitions of $X$ into parts of size $O(W^D)$, cutting each edge
on at most an $O(L/W)$ fraction of indices. Use ambient distances,
even in disconnected descendants. Tests up to distance $3W$ from
$X$ are exact inside $B(o,4T)$ by the triangle inequality and
use the following recursion~\cite{Savitch}. For a walk of length
at most $\ell>1$ try each intermediate vertex, testing distances
at most $\lfloor\ell/2\rfloor$ and $\lceil\ell/2\rceil$ in
sequence. For $\ell=1$ test equality or adjacency, and for
$\ell=0$ equality. Each level stores only a constant number of
names and counters. The depth is $O(\log T)$ and the enumeration
and port routines reuse polylogarithmic scratch. Filtering by
distance to $o$ also enumerates $X$.

\topic{Doubling metrics.}
Use separated centers as in~\cite[Theorem~3.2]{GKL}. Starting
with $N_0=X$, at levels $i=1,\ldots,1+\log_2 W$ retain a maximal
subset $N_i\subseteq N_{i-1}$ with mutual distances strictly
greater than $R_i=2^{i-1}$. Each old point is within $R_i$
of a retained one. Thus $N=N_{1+\log_2 W}$ covers $X$ within
$2W-1$ and is $W$-separated.

Here is a deterministic implementation without storing the sets.
On $N_{i-1}$ join distinct points at distance at most $R_i$.
Degrees are bounded by a fixed constant $b_0$ since old points
are more than $R_i/2$ apart and two doublings cover a radius-$R_i$
ball by balls of diameter at most $R_i/2$. Give each vertex the
following color. For each neighbor take the first bit where their
fixed-width enumeration ranks differ. Use the sorted set of these
positions together with the vertex's bits there. Adjacent colors
differ even when their position sets agree. There are only
$O((\log T)^{b_0})$ colors. Greedily retain a vertex if no
earlier-color neighbor was retained. This is maximal.
To test retention, scan $X$ for neighbors using membership queries
at the preceding level. Recompute colors as needed. Recursive
queries either decrease the level or strictly decrease the color
at that level. With $P$ colors the depth is $O(P\log W)$,
with polylogarithmic space per frame.

For each integer radius $2W\le r<3W$ assign every point to the
first center within $r$ in enumeration order. If an edge $xy$ is cut, the earlier of the two assigned centers
lies within $3W$ of $x$ and covers exactly one endpoint. There are $O(1)$ such candidates by three doublings,
and each distinguishes the endpoints for at most one radius.
This gives the required $O(1/W)$ fraction.

\topic{Growth alone.}
Use all of $X$ as centers, ordered by priorities, with radii
$W\le r<2W$ (cf.~\cite[Lemma~3.11]{LeeNaor}). For a prime
$p>|X|$ of $O(\log T)$ bits found by trial division, an index
gives $r$ and five coefficients over $\F_p$. Order centers by
the degree-at-most-four polynomial evaluated on their distinct
ranks, breaking ties by rank. Assign each point to the first
center within $r$. In both constructions each part lies in a
ball of radius at most $3W$.

Uniform coefficients give five-wise independent priorities by
interpolation~\cite{MinWise}. Among $n\ge2$ centers fix one priority
at $j$. The number $Y$ of others strictly below it has conditional
mean $\mu=(n-1)j/p$. Four-wise independence gives
$\mathbb E[(Y-\mu)^4\mid j]\le\mu+3\mu^2$ by expanding centered
indicators. Winning requires $Y=0$, with probability at most
$4/\mu^2$ for $\mu\ge1$. The range $\mu<1$ has mass $O(1/n)$.
Each range $2^i\le\mu<2^{i+1}$, $i\ge0$, has mass $O(2^i/n)$
since $p\ge n$. Summation gives a winning probability $O(1/n)$
for any center, also true for $n=1$.

For an edge $xy$ let $U_r=X\cap(B(x,r)\cup B(y,r))$.
A cut requires the first center in $U_r$ to lie outside $U_{r-1}$,
whose centers cover both ends. Summing over radii, the cut fraction
is at most
\[
 \frac{O(1)}{W}\sum_{r=W}^{2W-1}
 \frac{|U_r|-|U_{r-1}|}{|U_r|}
 \le \frac{O(1)}{W}\log_2\frac{|U_{2W-1}|}{|U_{W-1}|}
 =O(\Lambda/W).
\]

\topic{Exact selection.}
Take $W$ the largest power of two at most $(m\Lambda L)^{1/(D+1)}$,
handling bounded $T$ directly. Write $J=W$ or $Wp^5$ respectively.
Summed over indices, internal crossings in a length-$m$ call
are at most $H=c b m L J/W$ for a fixed sufficiently large integer
$c$. Apply Lemma~\ref{lem:select} with $J$ in place of the shift
count. For each ancestor test, a move internal to that
ancestor contributes at departure the number of indices in the tested interval
separating its endpoints, computed by enumeration. Others contribute
zero. All totals have $O(\log T)$ bits. Each history selects one
index even when partitions repeat.

Record both endpoint names instead of cell and displacement.
Regions are intersections described by ancestor indices and
center names. Enumerate nonempty parts by center rank and cells
by repeated scans. Lemma~\ref{lem:glue} and \eqref{eq:bisect}
use only membership. The per-scale tape and record cost is
$O(W^D+(1+mL/W)\Lambda)=O((m\Lambda L)^\gamma+\Lambda)$.
Indices, target stacks and regenerated queries add only
$\poly(\log T)$ over the chain. Sum as in \eqref{eq:cost}.
Sections~\ref{sec:arithmetic}--\ref{sec:applications} need no
further geometry.
\end{proof}

\topic{Examples.}
Uniform volume doubling implies metric doubling. Indeed, for
a maximal set of points more than $r/2$ apart in $B(x,r)$,
the disjoint radius-$r/4$ balls lie in $B(x,2r)$ and each has
volume at least a constant fraction of that ball by four doublings
(use bounded degree for small $r$). The converse fails for a ray
attached to the origin of the square grid. Each ball is a union
of at most two balls in the two subgraphs. Each subgraph is
doubling by subdividing coordinate boxes, hence so is their union.
At integer distance $r$ along the ray the radius-$r$ ball has linear
size and the radius-$2r$ ball quadratic size. The bound is
$O((T\log T)^{2/3})$.

On the discrete Heisenberg graph~\cite{Blachere} the moves are
$(x,y,z)\mapsto(x\pm1,y,z)$ and $(x,y,z)\mapsto(x,y\pm1,z\pm x)$
with matched signs. Translation by
$(x,y,z)\mapsto(a+x,b+y,c+z+ay)$ preserves the moves.
At the origin $|x|,|y|\le r$ and $|z|\le r^2$ in a radius-$r$
ball. Conversely a rectangular walk of sides $u,v$ returns
horizontally and changes $z$ by $uv$, with either sign by
orientation. For $h=\lfloor r/10\rfloor\ge1$ two such loops
realize every $|z|\le h^2$ by division by $h$ (sides $h$ and
the quotient, then $1$ and the remainder). Moving in $y$ and
then $x$ reaches any $|x|,|y|\le h$ without changing $z$.
Thus volumes are uniformly $\Theta(r^4)$. Enumerate the bounding
coordinate box for radius $4T$ and test reachability within it
by midpoint recursion. The bound is $O((T\log T)^{4/5})$.

\section{Signed contraction on a rectangle}\label{sec:rectangles}

We derive the ingredients of Lemma~\ref{lem:cruz} from
Cruz~\cite[Sections~4--6 and Appendix~A]{Cruz}, using a formal
variable $z$ and integer coefficients before evaluation in the ring.

\topic{Coding a label.}
One multiset lists distinct positive weights $p_1<\cdots<p_m$
with multiplicities $n_i$. Set $p_0=0$ and $d_i=p_i-p_{i-1}$.
Write $m$ in unary with a terminator, then each $d_i,n_i$ in
binary preceded by the unary length of that binary word.
For a weight bound $u$,
\[
 \sum_i(m-i+1)d_i=\sum_i p_i\le u,\qquad
 \sum_i i n_i\le\sum_i p_i n_i\le u .
\]
In either list, if $r$ entries reach $2^j$ then
$2^j r(r+1)/2\le u$, by taking the $r$ smallest coefficients.
Hence the total number of binary digits in each list is at most
$\sum_{j\ge0}\sqrt{2u}\,2^{-j/2}<5\sqrt u$, and $m\le\sqrt{2u}$.
For $u\ge1$ encode both multisets in $80\lceil\sqrt u\rceil$
bits with trailing zeros. For $u=0$ use the empty string.
Require positive canonical words, the prescribed number of pairs,
the weight bound and zero padding. Repeated scans recover a
multiplicity or stream the sorted list. Reject a field as soon
as it exceeds the budget. This uses $O(\log s)$ bits for
polynomially bounded $u$.

\topic{Local rules.}
Place the four local views in the array
$\left(\begin{smallmatrix}x&y\\u&v\end{smallmatrix}\right)$.
The view at each corner consists of the outgoing and incoming
multisets on its diagonal. The weights at $x,v$ are both $a$
and those at $y,u$ both $b$. Put $H=a+b$. Write $x\sim v$
if the outgoing multiset at $x$ equals the incoming one at $v$
and vice versa. This tests agreement of the global copies.

Number the outgoing occurrences at each corner, ordering first
by type. Each source chooses a corner other than its own and an
incoming type there, meeting every target multiplicity exactly.
Equal targets at a corner have no individual names. A diagonal
transfer requires equal types and contributes $1$. For a side
transfer between types $i,j$ write
\[
 d(i,j)=i\mathbin{\oplus}j,\qquad
 P_{ij}(z)=(-1)^{\langle i,j\rangle}z^{d(i,j)} .
\]
Here $\oplus$ is bitwise exclusive or interpreted as an integer,
and the exponent of $-1$ is the binary dot product modulo two.
Use $P_{ij}(z)$ vertically and $P_{ij}(z^{-1})$ horizontally.
On a side touching $x$ multiply also by $1-z^2$ vertically or
$1-z^{-2}$ horizontally. This second term is called a detour.

Sum the products over all assignments and denote the coefficient
of $z^k$ by $\Pi_k(x,y,u,v)$. The exponent is the grade. Since
$d(i,j)\le i+j$ and $d(i,j)\equiv i+j\bmod 2$, each exponent
has absolute value at most the combined weight of the two ends
and the same parity as that weight. This also holds on diagonals.
Thus $k$ is even and $|k|\le2H$. Substituting $z=1$ kills every
assignment using a side at $x$. The remaining transfers at $x$
exhaust $v$ by equality of weights and positivity of each weight.
Only the other diagonal remains. Each compatible assignment is
unique because equal targets are indistinguishable. Hence
\[
 \sum_k\Pi_k=\ind_{\{x\sim v\}}\ind_{\{y\sim u\}},\qquad
 \Pi_k(x,y,u,v)=\Pi_{-k}(x,u,y,v).
\]
The second equality follows by transposing the array, carrying
each local view unchanged and reversing the grade.

\topic{Cutting between the rows.}
A message $m=(m_\downarrow,m_\uparrow)$ is a pair of multisets
of intermediate types. In the upper half use the three sites
$x,y,m$ and in the lower half $u,v,m$. At the message site the
upper half has outgoing $m_\uparrow$ and incoming $m_\downarrow$,
and the lower half has the reverse. Use the same assignment
rules between distinct sites. Within a row keep the horizontal
factors above. For a transfer to or from the message site, with
corner type $i$ and message type $\tau$, use
\[
\begin{array}{c|ccc}
\text{corner}&x&y\text{ or }u&v\\ \hline
\text{factor}&(1-z^2)P_{i\tau}(z)&\ind_{\{i=\tau\}}&P_{i\tau}(z).
\end{array}
\]
Let $U_j(x,y;m)$ and $D_j(u,v;m)$ denote the coefficients of
$z^j$ in these two half sums. We claim
\begin{equation}\label{eq:halves}
 \Pi_k(x,y,u,v)=
 \sum_{\wt(m)\le H+k/2}\ \sum_{c=-3H}^{3H}
 U_{k-c}(x,y;m)D_c(u,v;m).
\end{equation}

First, each half-grade is at least $\wt(m)-H$. A horizontal
transfer loses at most its two endpoint weights. Each message
transfer gains at least $\tau-i$ since $\tau\le i+d(i,\tau)$,
including the equality case at a copying corner. Summing proves
the bound. Thus for total grade $k$ the message has weight at
most $H+k/2$ and $\wt(m)-H\le c\le k+H-\wt(m)$.
This justifies finite coefficient sums for the stated range of $k$.

For each type and direction join the transfers into the message
in order of their original corner sources to the numbered sources
of that type leaving the message on the other side. Cutting in
the same order inverts this operation. There is no permutation
factor. The joined transfers on $yu$ enforce equality, and those
on $xu,yv$ give exactly the vertical factors. On $xv$ sum over
the intermediate type using the formal series identity
\[
 (1-z^2)\sum_{\tau\ge0}P_{i\tau}(z)P_{\tau j}(z)=\ind_{\{i=j\}} .
\]
For $i\ne j$, toggling a bit of $\tau$ where $i,j$ differ preserves
the total exponent and reverses the sign. For $i=j$ the sum is
$\sum_{r\ge0}z^{2r}$ since $\tau\mapsto i\oplus\tau$ is a
bijection. Each coefficient uses finitely many intermediate
types. This proves \eqref{eq:halves}. Transposition gives the
column formula with $-k$ in place of $k$ and bound $H-k/2$.
All final identities are finite sums and products with integer
coefficients and hold in every commutative ring with identity.

\topic{Evaluating one coefficient.}
Let $W$ be the combined weight of all sources and targets in
a half, initially $H+\wt(m)$. Fix the source order by site,
type and occurrence. A recursive call specifies a source interval,
the remaining target multisets by site and a desired grade.
Reject unequal numbers of sources and targets or grades outside
$[-W,W]$. Empty lists give one at grade zero and zero otherwise.

In each nonempty assignment there is a unique first source
where the running weight of matched pairs reaches half of $W$.
Enumerate this pivot, its target site and type, and one monomial
of its factor. Remove one such target and enumerate a submultiset
of the remaining targets for the sources before the pivot.
The complement goes to the suffix. If the prefix weighs $w$
and the pivot pair weighs $e$, require
$2w<W\le2(w+e)$. Sum over prefix grades in $[-W,W]$,
fixing the suffix grade by subtraction of the prefix and pivot
grades. Multiply the two recursive answers and the pivot sign.
Every assignment with its monomial choices occurs exactly once.

At current weight $W$, store the target multisets and trial
submultisets in the codes above, using a constant number of
$O(\sqrt W)$-bit strings. The source interval indexes the original
read-only lists. Counts, grades, offsets and ring elements cost
$O(\log s)$ bits per level. Each child has weight at most $W/2$.
Serial evaluation therefore uses $O(\sqrt W+\log^2 s)$ bits
including the retained trials on the active chain.

\section*{Declaration of generative AI and AI-assisted technologies in the manuscript preparation process}
During the preparation of this work, the author used ChatGPT (OpenAI) for copyediting, grammatical correction, and language polishing of the manuscript. The author reviewed and edited the resulting text as needed and takes full responsibility for the content of the article.

\end{document}